\documentclass{aa} 

\usepackage{graphicx}
\usepackage{txfonts}
\usepackage{subcaption}       

\usepackage{lscape}        
\usepackage{placeins}   

\begin{document}

   \title{Gravitational wave detection of ultra-compact binary sources using the IDA and USGS seismic arrays}

   %\subtitle{Preliminary results}

   \author{Ray Abma\corrauth{ray.abma@utexas.edu}        % use \corrauth for the corresponding author
        }
   \institute{Bureau of Economic Geology \\
John A. and Katherine G. Jackson School of Geosciences \\
The University of Texas at Austin \\
University Station, Box X \\
Austin, TX 78713-8924, USA}

   %\date{Received 29 April 2026}
   \date{}

% \abstract{}{}{}{}{}
% 5 {} token are mandatory
 
  \abstract{
  % context heading (optional)
  % {} leave it empty if necessary  
 %  {Optional, leave empty if necessary.  The heading %“Context” is used when needed to
%give background information on the research conducted in %the paper}
  % aims heading (mandatory)
 %  {Mandatory. The objectives of the paper are defined %here.} 
  % methods heading (mandatory)
 %  {Mandatory. The methods of the investigation are %outlined here}
  % results heading (mandatory)
 %  {Mandatory. The results are summarized here.}
 % % conclusions heading (optional), leave it empty if %necessary
 %  {Optional, leave empty if necessary.  “Conclusions” %can be used to
%explicit the general conclusions that can be drawn from %the paper.}

Four sources of gravitational waves have been detected using low frequency seismic arrays. Three of these sources, J0806.3+1527, J153932.16+502738.8, and ZTF J2243+5242, are ultra-compact binary white dwarf star systems. Another source is M31 UCXB-1, a recently discovered white dwarf star orbiting a black hole in the bulge of M31, the Andromeda galaxy. These sources have been detected using seismic data from the IDA (International Deployment of Accelerometers) and a similar seismic array maintained by the USGS (United States Geological Survey). 
The signals from binary sources of gravitational waves are weak, but these long continuous seismic recordings allow gravitational wave signals to be detected. 
The orbital periods of these sources accurately match those of X-ray and optical telescopes, except for those of J0806.3+1527, which are off by almost a perfect factor of two, as might be expected for the difference between the signal period and the orbital period.
The ability to detect the very weak signals of these sources can be explained by stochastic resonance, 
where a long weak signal perturbs a stronger signal.
This method might be used to detect other short period binary star systems 
and may be useful in increasing the sensitivity of 
proposed gravitational wave detectors such as LISA for targets with approximately constant signal frequencies and long time extents.  
}


   \maketitle

%%%%%%%%%%%%%%%%%%%%%%%%%%%%%%%%%%%%%%%%%%%%%%%%%%%%%%%%%%%%%%

\nolinenumbers

\section{Introduction}

%\pagenumbering{Roman}% Capital 'R': uppercase Roman numerals
%\blindtext[1]

Gravitational wave signals from impulsive sources such as black hole and neutron star collisions create relatively short signals.
These short signals range from those that last less than a second to those that last several seconds.
LIGO (Laser Interferometer Gravitational Wave Observatory) can detect these events using sensitive interferometers that are ideal for these impulsive sources.

LIGO's detections of impulsive sources may be compared to the detection of ultra-compact binary systems generating continuous signals.
The gravitational wave signals generated by ultra-compact binary star systems are weak, but they are almost continuous.
Using these continuous signals for gravitational wave detection provides an opportunity to obtain a new window for astronomical observations.

This contrast between impulsive and continuous gravitational wave signals may be compared to the geophysical use of explosive sources to the use of the relatively long signals used with the Vibroseis source method.
Vibroseis is an industrial seismic source method that is an alternative to explosive sources for land seismic acquisition.
Instead of explosives, Vibroseis acquisition uses long sweep signals that extend over several tens of seconds.
Correlating the recorded signals with the source sweeps generates results that are similar to those obtained with explosives without the environmental impact of drilling a large number of source holes and without the hazards associated with handling high explosives. 

Although gravitational wave signals from ultra-compact binary star systems are very weak, analyzing the long continuous signals from these systems provides opportunities to extract their gravitational wave signals.
Here, two seismic arrays of sensitive accelerometers, the IDA (International Deployment of Accelerometers) array and the USGS (United States Geological Survey) array of accelerometers, are used to detect these long, weak signals.

The original cleaned IDA data for this work were provided by Professor Greg Beroza of Stanford University (\citet{Beroza1}, \citet{Beroza2}). 
The IDA data from the years 1984 to 1987 were recorded with 20 second time sample intervals. 
The 1984 to 1987 scans used only about 12 out of 24 stations due to background noise and gaps in recording.
The 2017 data used later were a combination of the IDA and USGS arrays.
Only 21 of 38 stations were used with the 2017 data.   
In all cases a year of data was used, but denoising removed significant portions of the recorded data.

\begin{figure}[ht!]
    %\begin{figure}
         \centering
         \includegraphics[width=0.4\textwidth]{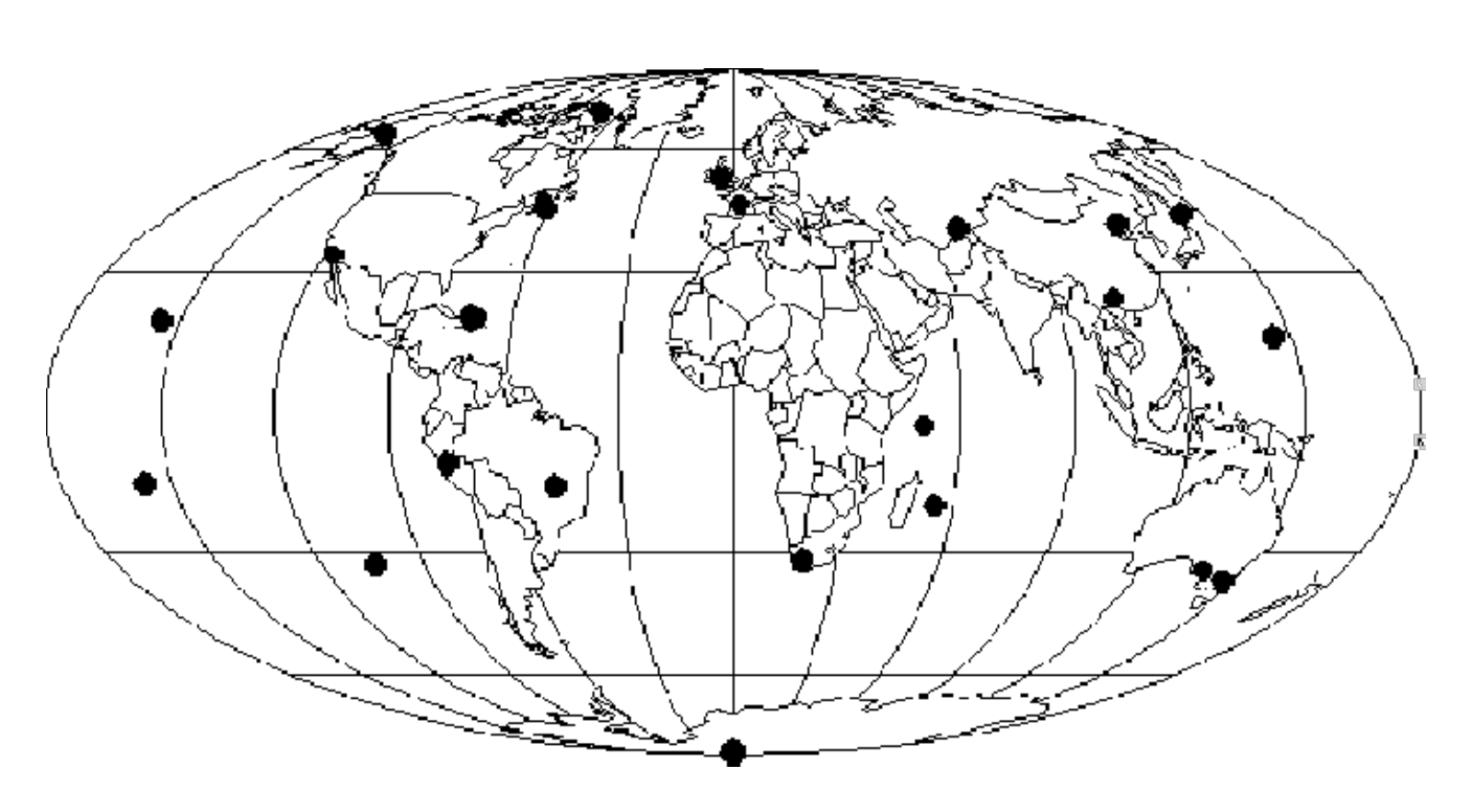}
       \caption{The IDA stations in 1987.}
          \label{world}
    \end{figure}

The detectors in the IDA and USGS arrays consist of STS-1 and STS-2 accelerometers that are distributed around the Earth to monitor earthquakes and other seismic signals.
These accelerometers are broad band detectors with 24-bit digitizers that are relatively sensitive.
The STS detector's vertical signal was used in this work.
Although these are sensitive to low frequencies, they are not calibrated for the very low 
frequencies considered here, those with periods of 5 to 15 minutes, since signals with these
frequencies are seldom utilized.  The locations of the IDA accelerometers in 1987 are shown in 
Figure~\ref{world}.

    %\begin{figure}[ht!]

The earliest work on this method of detecting gravitational waves occurred at the Stanford Exploration Project at Stanford University (\cite{abma1992}).
These efforts were failures, mainly because of the limited computer capabilities available at that time.
More success was achieved later at the Texas Consortium for Computational Seismology at the University of Texas at Austin (\cite{AbmaTCCS19}, \cite{AbmaTCCS25}).  
More modern and more capable computational resources made the necessary memory requirements available and made the required run times small enough to make the computations practical.
Much of this work was inspired by industrial seismic methods, and some of these techniques employed in detecting gravitational waves might
be applied to industrial applications (\cite{abma2026}).

Four ultra-compact binary star systems have been detected using the IDA and USGS arrays.  
The orbital times are consistent with those found using X-ray and optical telescopes. 
Although the gravitational wave signal amplitudes are much smaller than the natural sensitivity of the accelerometers used in these arrays,
the long signal lengths and stochastic resonance allow for the detection of the weak gravitational waves from these binary star systems.

This paper will review the application of stochastic resonance analysis and other geophysical methods applied to IDA and USGS data to detect weak gravitational wave signals from binary star system signals.
The signals from these four sources show the consistency of the signals over the five years analyzed. 
These signals also show that the orbital periods are approximately consistent with those found by other observatories. 

% review, claim, agenda

\section{Extracting weak signals}

\begin{figure*}[ht!]
    \resizebox{\hsize}{!}
             {\includegraphics {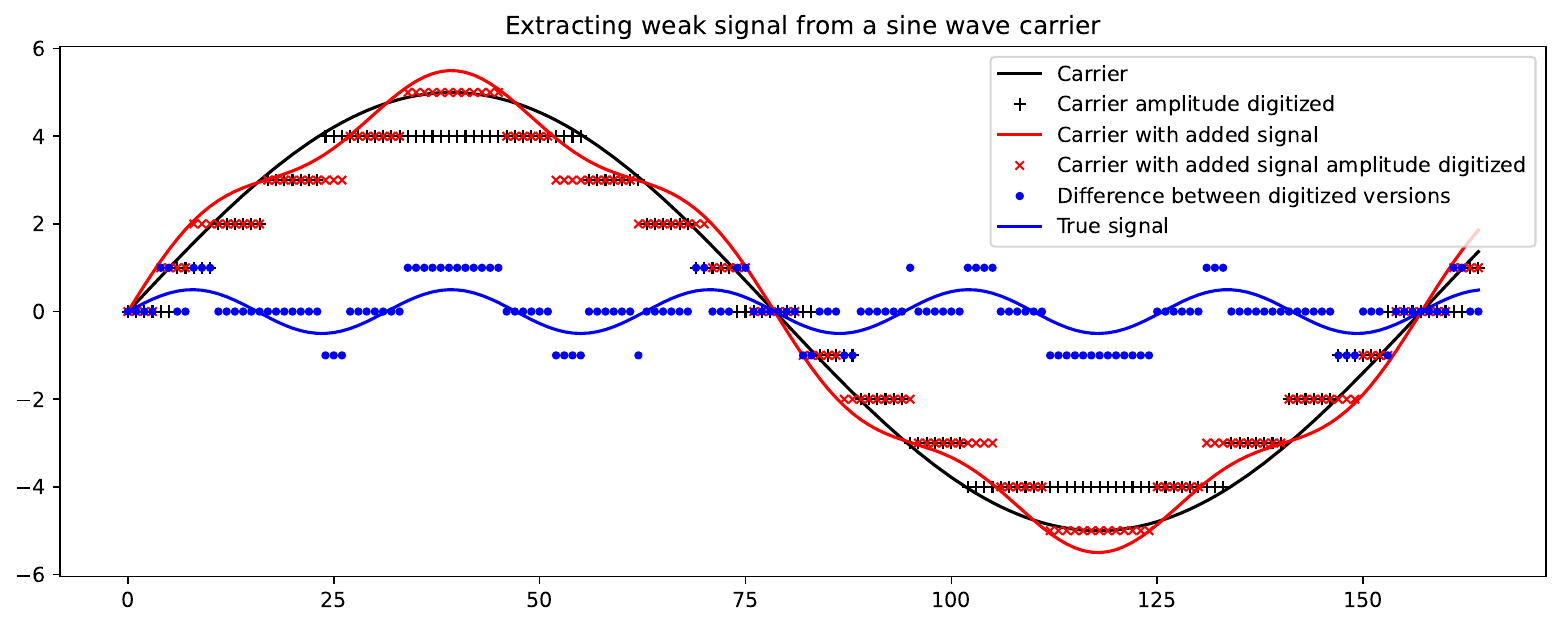}}
       \caption{Extracting a weak signal with a strong carrier signal.}
          \label{both-5-0.5-v04}
 \end{figure*}

The main question to be addressed here is how a signal that is weaker than a detector can normally record may be extracted from a time series. 
Our intuition suggests that these weak signals, weaker than the accelerometers can detect directly, 
could not be extracted from the data.
The sensitivity of a detector is generally considered to be the increment between the recorded amplitude values of the recorded signal, 
here referred to as the amplitude digitization increment.
If the signal contains a predictable time series, for example, 
a sinusoidal series or random noise that is consistent enough to cancel out reliably over time, 
a perturbation of these predictable time series may be detectable.
This is an example of stochastic resonance.
Either sinusoidal series or random noise may be considered as a carrier signal.
 Figure~\ref{both-5-0.5-v04}  provides an explanation of this idea.

 In the example shown in Figure~\ref{both-5-0.5-v04}, the amplitudes of the recorded signal are limited to the increments of the digitization of the amplitude,
 where in this example, the allowed recorded amplitudes are the integers $\dotsb$ -3, -2, -1, 0, 1, 2, 3, $\dotsb$.
In Figure~\ref{both-5-0.5-v04} the black line shows a sinusoidal series, which is the carrier signal.
Any perturbation of this carrier signal, even though it is small, will occasionally flip an amplitude from one sample value to the next value of the allowed amplitude digitization increments.

The carrier signal in Figure~\ref{both-5-0.5-v04}, the black line, 
is easily predicted since it is a pure sinusoidal.
If the carrier signal is perturbed by the small desired signal, the blue line in this case,
it will perturb the carrier signal, the black line, 
generating the red line, a perturbed version of the black line. 
Even if the weak desired signal is smaller than the increment in the digitization of the amplitude,
the perturbation will cause variations in the digitized carrier signal that are detectable.  

When the received signal is digitized into the allowed increments in the digitization of the amplitude,
the digitized recorded signal  (the red Xs in Figure~\ref{both-5-0.5-v04})
will occasionally be different from the expected digitized carrier signal 
(the black crosses in Figure~\ref{both-5-0.5-v04}).
The blue dots in Figure~\ref{both-5-0.5-v04} are the difference between the expected digitized recorded signal, 
which is the digitized sinusoidal carrier signal (the black crosses)
and the actual digitized recorded data with the added weak signal 
(the red Xs).
Although the resulting blue dots do have amplitudes that fall on the allowed amplitude digitization increments,
they are somewhat sparse.
These blue dots still appear with the same frequency as the desired weak signal, 
so a Fourier transform can extract the weak desired signal from the digitized recorded signal.
This separates the sinusoidal carrier signal and 
the perturbations caused by the weak desired signal from each other. 
This separation works despite the desired signal being so weak that it 
would not excite any response from the detector on its own.

\begin{figure}
         \centering
         \includegraphics[width=\hsize]{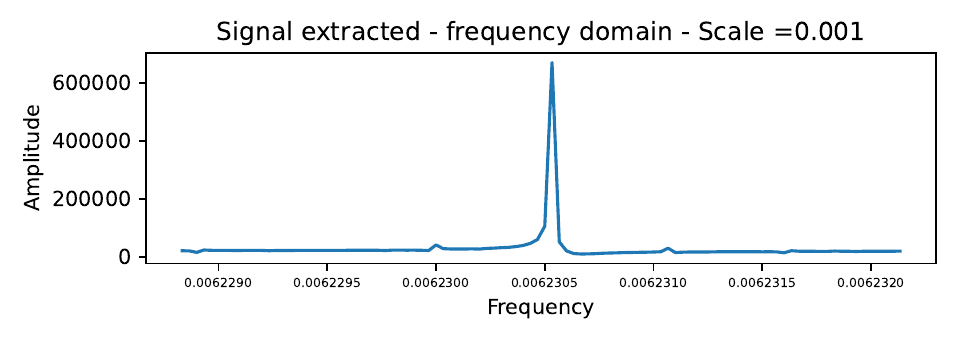}
         \caption{A signal extracted that is smaller than the amplitude digitization.
         The signal in this case is one thousandth that of the amplitude digitization.}
         \label{S1}
     \end{figure}

\begin{figure}
         \includegraphics[width=\hsize]{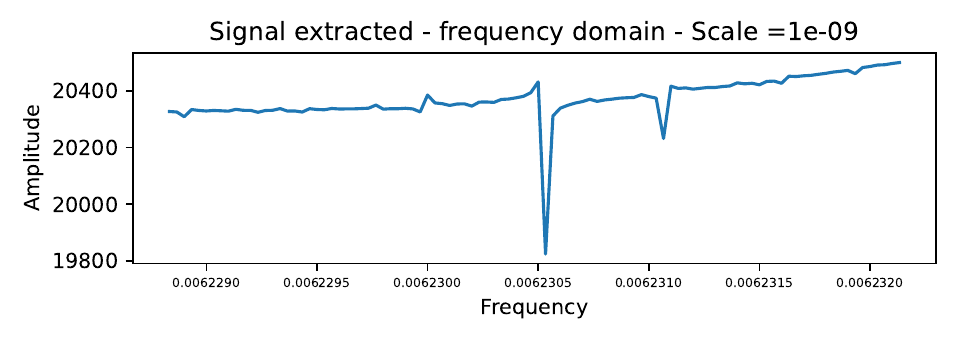}
         \caption{A signal extracted that is smaller than the amplitude digitization. 
         The signal in this case is one billionth that of the amplitude digitization.}
         \label{S2}
      \end{figure}

\begin{figure}
         \includegraphics[width=\hsize]{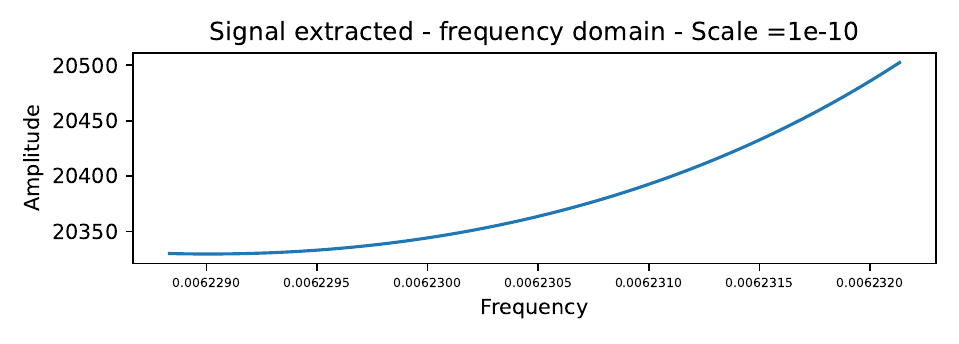}
         \caption{No signal is extracted
         when the signal is 10 billion times less than that of the amplitude digitization.}
         \label{S3}
     \end{figure}

If the desired signal is fairly strong, as in Figure~\ref{both-5-0.5-v04}, 
analysis of a short time series will show the response of that signal.
If the desired signal is fairly weak, the carrier signal will be perturbed less often, 
and a longer time series will be needed to detect it.
If the desired signal is very weak, the carrier will only occasionally be perturbed 
and the desired signal will only be detected if a very long time series is used.
The simulated examples in Figures~\ref{S1} to~\ref{S3} use 3 million samples.
For the actual signals detected in 
Figures~\ref{J0806_single_v10} to~\ref{J2243_column} about 3 million samples were used for the 2017 data, and 1.5 million samples were used for the 1980's data.

Figure~\ref{S1} shows the results of applying a Fourier transform to a long simulated signal.  
To illustrate the idea, a sinusoidal carrier with an amplitude range of $\pm$ 50 is added to a signal with an amplitude of 0.001.
The result is then truncated to integers and then converted back to floating point numbers.
The absolute value of the Fourier transform of these converted data is shown in Figure~\ref{S1}.
The weak signal is clear, despite the truncations of the samples. 
In this case, the signal approximates a weak signal carried by a strong signal for a year of data recorded at an interval of 10 seconds, about 3 million samples, and 150 stations. 
This 10 second sample interval is the present sampling interval recorded by the IDA and USGS arrays, and the data length of 3 million samples corresponding to one year is used to generate the results seen in the simulations shown in Figures~\ref{S1}, \ref{S2}, and~\ref{S3}.

   %\begin{figure}[ht!]
         
         %\ContinuedFloat %      \usepackage{subcaption}

%\twocolumn

Figure~\ref{S1} shows the results with signal amplitudes that are a factor of 0.001 smaller than an integer.
Figure~\ref{S2}  show the results with signal amplitudes that are one billion times smaller than an integer.
With a signal that is one billion times smaller than an integer, there are artifacts in the output, but the signal is clear.
Figure~\ref{S3}  show the results with signal amplitudes that are 10 billion times smaller than an integer.  
In this case the desired signal is lost, showing a limit of the process.
The method of using a carrier signal or noise to carry a weak signal is referred to as stochastic resonance.

With real signals and real detectors, we would expect the perturbations to be somewhat noisy and expect the signal to be immersed in a strong noise field.  This makes the detection problem similar to that of the commercial sign-bit seismic acquisition method, where only the sign of the signals was recorded and the carrier signal was the background noise.  This technique made it possible to record many more stations than would be conventionally recorded with systems available in the early 1980s (\cite{cochran1973}), (\cite{obrian1982}), (\cite{Lee1982}), (\cite{Hollis1986}), (\cite{Shirley1983}), (\cite{Cook1984}), (\cite{Dellinger2009}).

In summary, we can detect signals that are much weaker than would be detected conventionally.  
This is a critical issue in the detection of gravitational waves from binary stellar sources
with seismic detectors.

\section{Examples}

\begin{figure}[ht!]
  \centering
             {\includegraphics[width=\hsize] {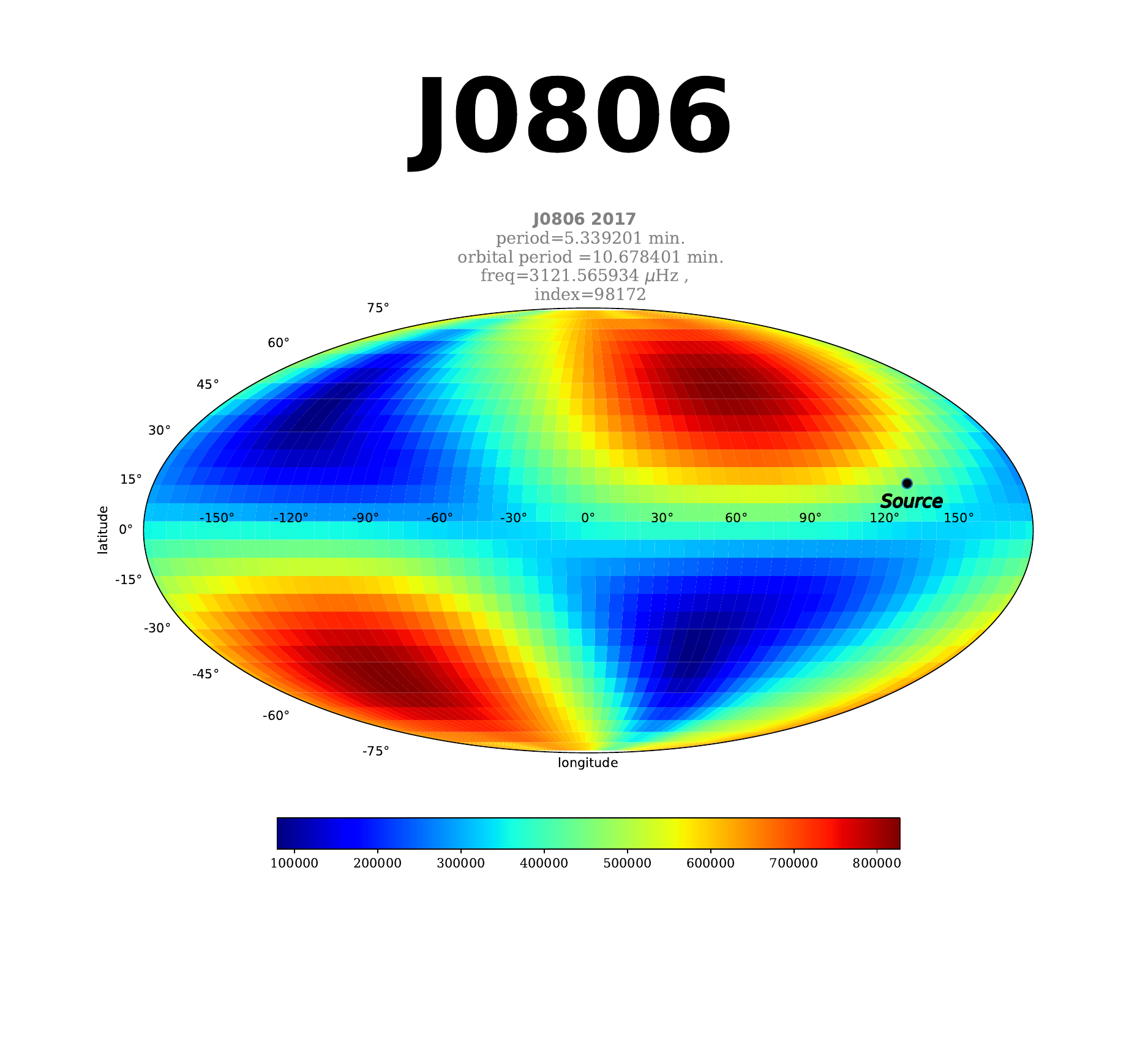}}
       \caption{The response to a gravitational wave signal from J0806.
       Note the symmetrical shape of the response pattern.  Also note the weakening of the signal in the horizontal zone near the 
       center of the figure.  This is caused by the shift in the signal due to the orbit of the Earth over a year.  The source location for J0806 is marked on this plot, showing the shift of the source response.}
          \label{J0806_single_v10}
 \end{figure}

Figure~\ref{J0806_single_v10} shows an extracted signal from the binary stellar source J0806.3+1527, referred to here as J0806, for a single frequency taken from one year.  
The sky is scanned for possible gravitational wave signals, which are plotted here.  
Since the present detection algorithm does not distinguish between directions 180 degrees apart, 
two images of the source appear. 
The position of the source is marked by the black asterisk.  

The positions of the images seen here do not accurately reflect the positions of the sources in the sky,
since the response of the earth to a gravitational wave is presently not well determined, 
and this uncertainty will be reflected in uncertainties in the positions of the source.
Also, in the case of J0806, the source is near the ecliptic plane.
Sources with positions near the ecliptic plane will have responses that are more disrupted by the movement of the Earth in its orbit than the responses of sources closer to the ecliptic poles.
J0806's location is closer to the ecliptic plane than the other sources considered here.
Sources with locations closer to the ecliptic poles show better correlations of the signals to the source locations.
 
All the gravitational wave responses seen here will be distorted to some degree
by the orbit of the Earth.
Signals  arriving that are perpendicular to the plane of the Earth's orbit are not strongly affected by the velocity of the Earth in its orbit.
Signals arriving along the plane of the Earth's orbit are distorted by the Doppler effect created by the velocity of the 
Earth as it moves toward and away from the source. 
Since parts of Earth's orbit have velocities that shift the frequency of the source to frequency samples above or below its actual frequency, the strength of its recorded signal is weakened.
The shift in the frequency of the source away from its original source frequency becomes a problem when using a fast Fourier transform,
which generates evenly spaced frequency values.
Also, for sources close to the plane of the Earth's orbit, the signal recorded in the direction of the source may be 
attenuated by the signal recorded when the Earth is at the other side of its orbit, 
since the phase of the signal may be different.
These effects will weaken the signal near a horizontal area close to the center of Figure~\ref{J0806_single_v10},
which, in turn, may move the direction of the detected source to the north and south.
The actual location of the source of interest is marked in each plot, making the distortions more obvious.
Note that J0806's signals are still strong in spite of its location which creates the 
maximum distortion.

The responses shown here are plotted in equatorial coordinates rather than in ecliptic coordinates.
Since the equatorial and ecliptic poles are about 23 degrees apart, 
the weak area around the horizontal zone close to the center of Figure~\ref{J0806_single_v10} will 
show a somewhat wider version of the distortion due to the Earth's orbit.

 \begin{figure}[ht!]
  \centering
             {\includegraphics[width=\hsize] {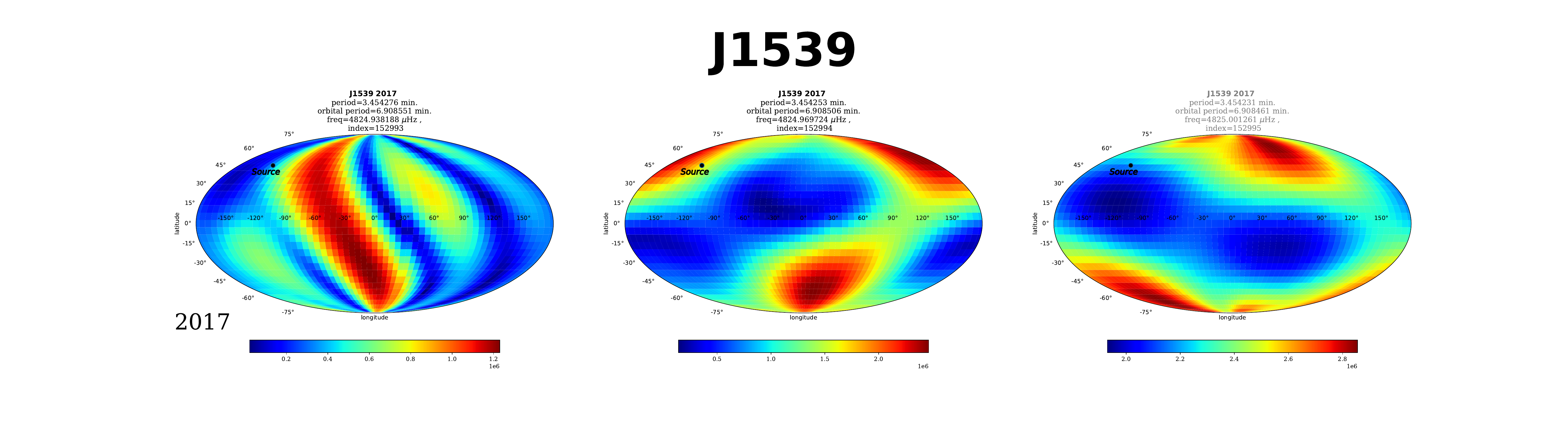}}
       \caption{The response to a gravitational wave signal from J1539 for three frequencies.  The plots on the right and the left are about 32 nano-Hz above and below the frequency of the signal shown in the center plot. The source location for J1539 is marked on this plot.}
          \label{J1539_horizontal_v09}
 \end{figure}

As an example of the sensitivity of the responses to frequency, Figure~\ref{J1539_horizontal_v09} shows the extracted signal from the J1539 binary source in the center plot, with the plots to the left and right showing the signal measured 32 nano-Hz above and below the center frequency.  
Even with a very small change in frequency, the character of the signal changes significantly.

\begin{figure*}[ht!]
    \centering
    \includegraphics[width=0.9\linewidth]{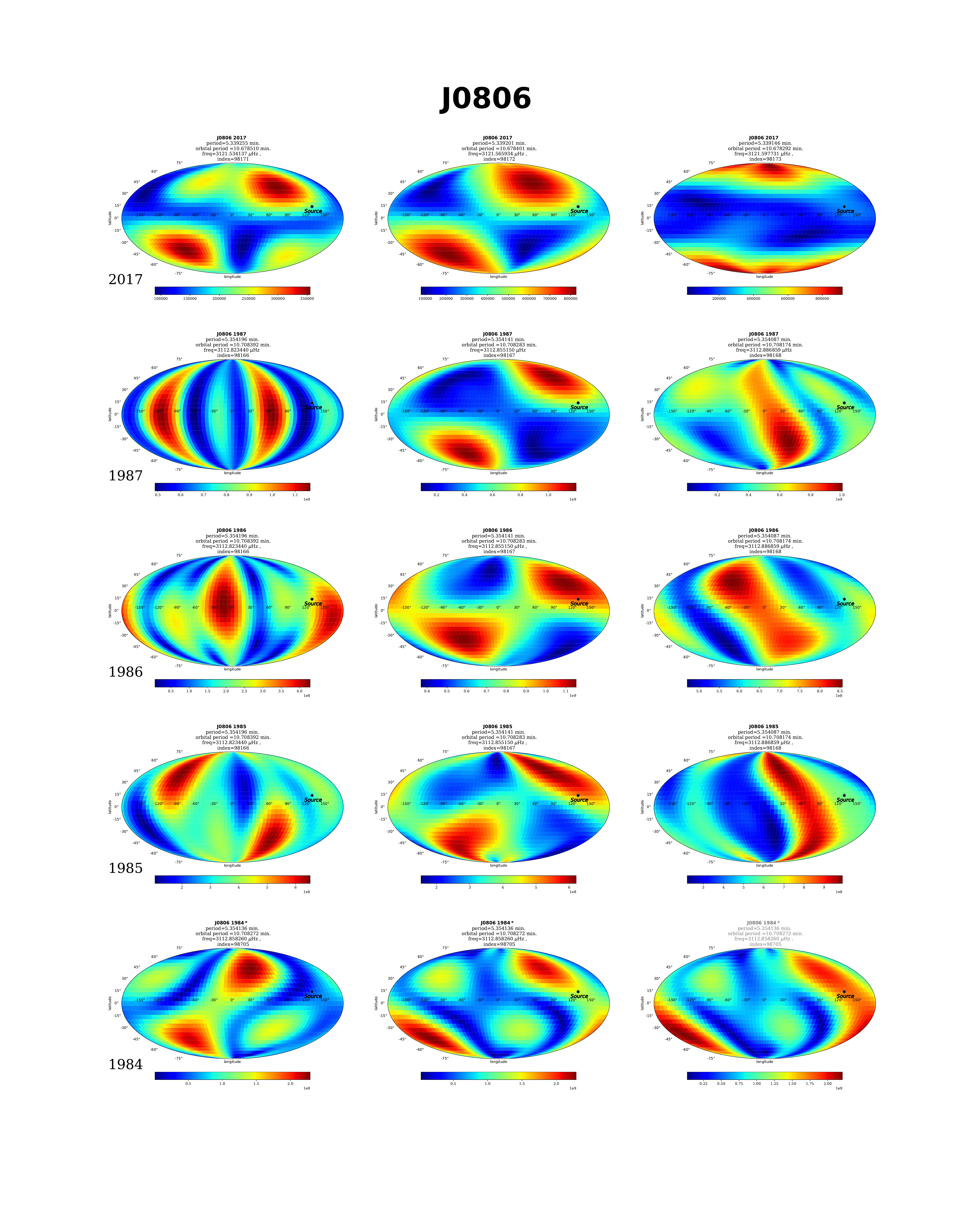}
    \caption{The response to a gravitational wave for three frequencies over five years.  The plots on the right and the left are about 32 nano-Hz above and below the frequency of the signal shown in the center plot.  This is the J0806 source, 
    a pair of white dwarf stars orbiting each other.}
    \label{J0806_3column_v10}
\end{figure*}

Although most of the detections display responses similar to those in Figure~\ref{J1539_horizontal_v09}, 
there are some examples that show an overlap of the desired signal over two frequencies,
for example, that seen in the upper row of Figure~\ref{J0806_3column_v10}.
This is probably due to an overlap of the signal between the two 
adjacent frequencies, which appears here as the orbit decays and the frequency of 
the signal starts to fall across two frequencies.
In this case, examining the strength signal shown by the color bars shows that the 
left upper plot is much weaker than that of the central upper plot.

To show the consistency of the signal over a longer time range, 
Figure~\ref{J0806_3column_v10} shows a consistent gravitational wave response from J0806 over five years, while the columns to the right and left of the center show little consistency in the expected gravitational wave signal. 
Again, the columns to the right and left of the signal in the central column show the 
recorded data 32 nano-Hz above and below the center frequency.

\begin{figure}
    \centering
    \includegraphics[width=0.6\linewidth]{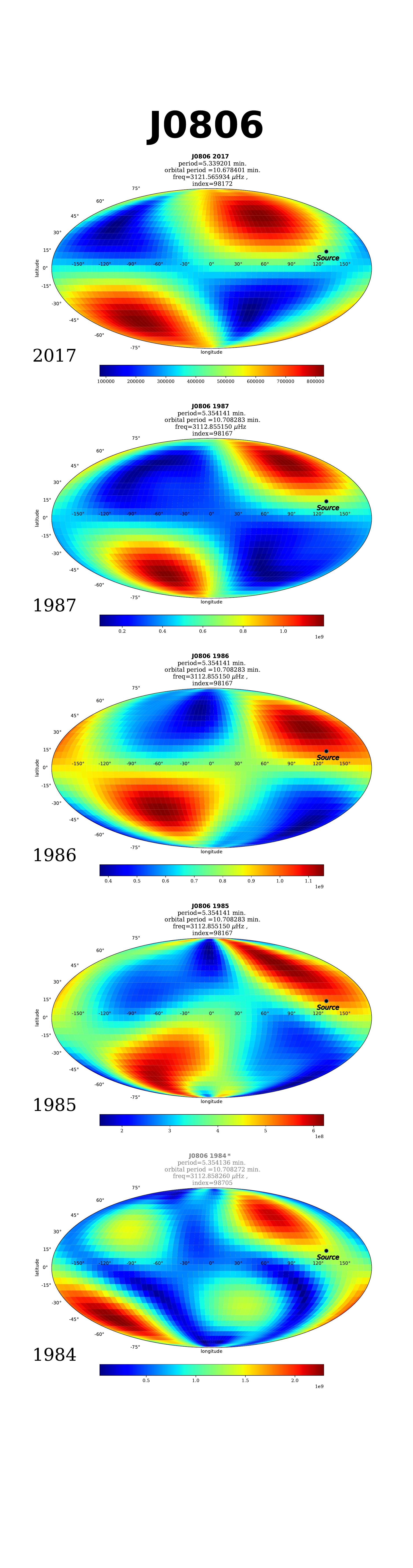}
    %\caption{This is the expected gravitational wave signal response to J0806, an ultra-compact binary system made up of two white dwarf stars.  The top row is taken from 2017.  The lower rows are from 1987, 1986, 1985, and 1984.}
    \caption{The responses of J0806, an ultra-compact binary system consisting of two white dwarf stars for five years.}
     \label{J0806_column_v10}
\end{figure}

\begin{figure}
    \centering
    \includegraphics[width=0.6\linewidth]{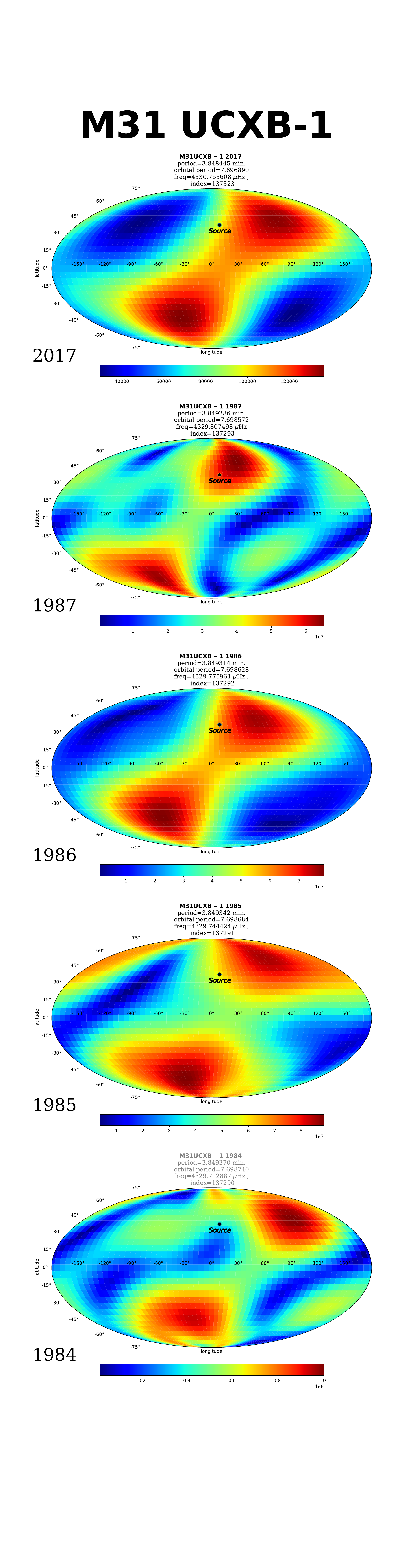}
    \caption{The responses from M31 UCXB1, a binary system consisting of a black hole and a white dwarf star.}
     \label{M31_column_v09}
\end{figure}

\begin{figure}
    \centering
    \includegraphics[width=0.6\linewidth]{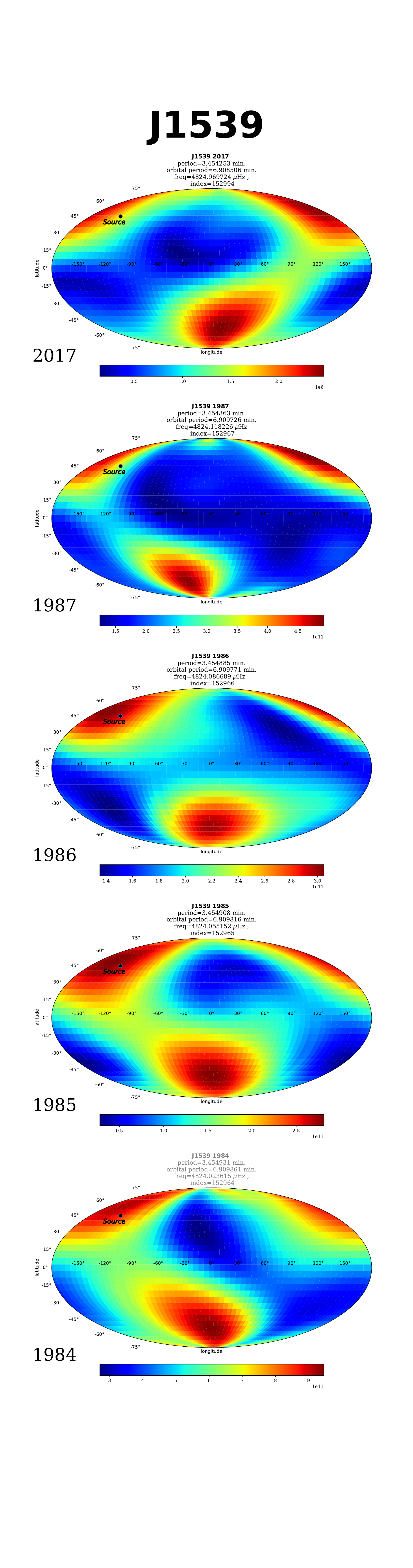}
    \caption{The responses for J1539, an ultra-compact binary consisting of two white dwarf stars.}
     \label{J1539_center_v09}
\end{figure}

\begin{figure}
    \centering
    \includegraphics[width=0.6\linewidth]{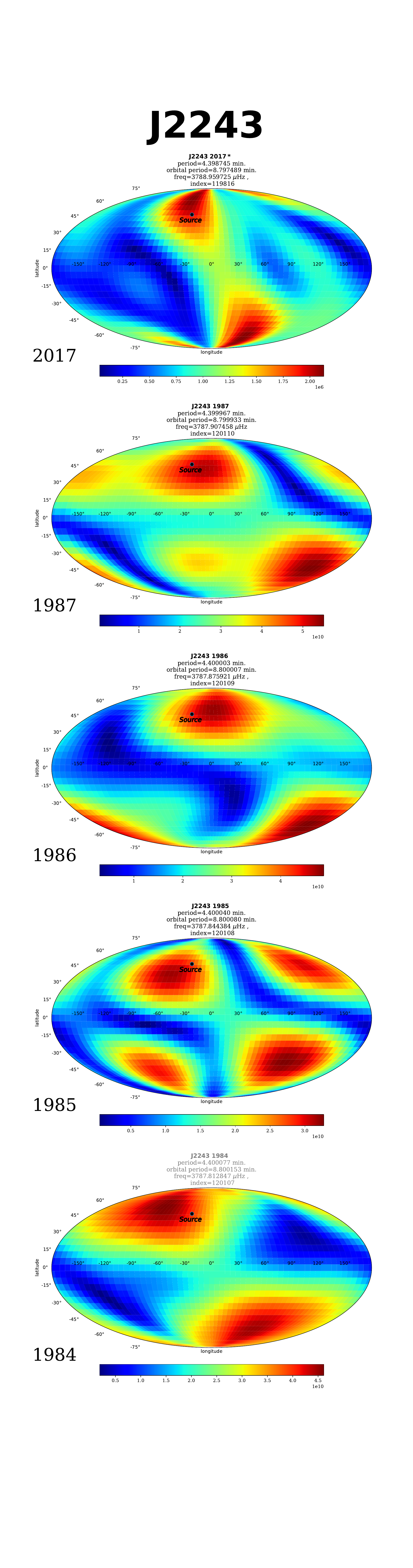}
    %\caption{The responses for J2243. The asterisk on the 2017 data indicates that a slightly different frequency increment was used to better extract the source signal by using a more accurate signal frequency.}
    \caption{The responses for J2243, an ultra-compact binary consisting of two white dwarf stars.}
     \label{J2243_column}
\end{figure}

The responses of J0806 are shown in Figure~\ref{J0806_column_v10}.
The top plot was taken from the data acquired in 2017 where the stations from both the IDA and USGS arrays were available.
The four lower plots were taken from the IDA in 1987, 1986, 1985, and 1984, from the top to the bottom. 
This arrangement also applies to Figures~\ref{M31_column_v09} to\ref{J2243_column}.
The orbital periods for J0806 from 1987, 1986, 1985 and 1984 are all about the same frequency, but the 2017 results are shifted to account for J0806's orbital decay over the 30 years between 1987 and 2017.
A frequency increase is expected from J0806 since the sources lose energy and the orbits decay by emitting gravitational waves. 

The timing of the detected signals measured by the ROSAT satellite, the VLT (ESO's Very Large Telescope), and 
the TNG (Telescopio Nazionale Galileo )
match the signals from J0806 in Figure~\ref{J0806_column_v10} well (\cite{israel2004takingpulseshortestorbital}). 
The ROSAT satellite found a signal period of 321 seconds, or about 5.35 minutes.  The signal period measured here was 5.35397 minutes in 2017.

One discrepancy between the VLT and TNG telescope measurements and the measurements taken from the seismic data concerns the orbital period for J0806.
This orbital period was previously assumed to be about 5.35884 minutes (\cite{israel2004takingpulseshortestorbital}). 
\cite{maggiore2007gravitational} shows that the orbital period is twice the gravitational wave period.
Finding that the gravitational wave signal from the seismic arrays is about 5.3392 in minutes in 2017 suggests that the true orbital period of J0806 taken from the seismic measurements was about 10.6784 minutes.

Some of the irregularities in the responses in Figures~\ref{J0806_column_v10} to \ref{J2243_column} are likely caused by irregularities in the detector positions and noise.   Ideally, we would like a dense regular grid of detectors. Unfortunately, the IDA and USGS sensors used are widely and irregularly spaced around the Earth.   The stations with the strongest noise were removed from the scans, reducing the number of stations and increasing the irregularity in the acquisition footprint.

Figure~\ref{M31_column_v09} shows signals received from M31 UCXB1, a source in the central bulge of the Andromeda galaxy detected by the Chandra X-ray orbiting telescope (\cite{yang2025}).  
From 1984 to 1987 the signal shifts by about 32 nano-Hz per year.  
The frequency shift caused by the orbital decay from the 30 years between 1987 to 2017 is consistent with the time shifts per year for the years 1984 to 1987. 
M31 UCXB1 is about 2.5 million light years away from our galaxy, compared to the other sources considered here which are less than a few thousand light years away.
The strength of the signals suggests that M31 UCXB1 is a strong source of gravitational waves.

Another source, ZTF J153932.16+502738.8, referred to here as J1539, is a binary white dwarf system in which two white dwarf stars orbit 
each other with a period of about 6.91 minutes (\cite{Burdge_2019}).
The ZTF in the name refers to the Zwicky Transient Facility, a telescope that searches for objects with variable brightness.
Figure~\ref{J1539_center_v09}  shows the responses for J1539 along with the actual location of the source. 
The signal frequency increases by about 32 nano-Hz per year, indicating a fairly fast orbital decay
in the J1539 system.
With an orbital period of 6.909 minutes, this is the shortest period seen in these four examples.

Figure~\ref{J2243_column} shows the responses from ZTF J2243+5242, hereafter referred to as J2243, a white dwarf binary discovered in 2020 (\cite{Burdge_2020}).
\cite{Burdge_2020} gave J2243 an orbital period of about 8.79 minutes. 
This matches the period obtained from the seismic accelerometers of about 8.7952 minutes, as seen in Figure~\ref{J2243_column}.
Figure~\ref{J2243_column} shows that the signal frequency here is increasing by about 32 nano-Hz per year, indicating a fairly fast orbital decay.

\section{Orbital decay rates}

Because the stellar systems considered here will lose energy by emitting gravitational waves, 
the orbits of these systems are expected to decay, and the orbital periods are expected to decrease with time.
Measurements of the details of the orbital decay times may be interesting, since these might give an indication that the two stars in the binary system are exchanging mass.

As mentioned above, the orbital period for J0806 was previously assumed to be about 5.35884 minutes (\cite{israel2004takingpulseshortestorbital}). 
Since the orbital period is twice the gravitational wave period,
this suggests that the orbital period would be 10.71768 minutes (\cite{maggiore2007gravitational}).
Finding that the gravitational wave signal from the seismic arrays is about 5.33920 minutes suggests that the true orbital period of J0806 was about 10.67840 minutes in 2017,
where the gravitational wave signal period is half that of the orbital period. 

Also, since no coherent gravitational waves were found at half the 5.35884 minute period,
as would have been expected since the gravitational waves have a signal period of half the orbital period (\cite{maggiore2007gravitational}),
this once again suggests a possible orbital period  of 10.71768 minutes as previously found.
The gravitational wave signal actually found from the seismic data at 5.33920 minutes suggests that the true orbital period of J0806 was about 10.67840 minutes for the 2017 detection and 10.7083 for the 1987 detection, with the uncertainty from the frequency increment being about 0.006 ms.

Table \ref{table:1} gives a summary of the orbital period parameters of J0806.
Its orbital period is 10.67840 minutes with an uncertainty of 0.006 ms for a single year.
For J0806, the orbital decay measured previously in the signal period was approximately -1.136 ms/year (\cite{israel2004takingpulseshortestorbital}).

For J0806, the orbital decay measured previously in the signal period was approximately -1.136 milliseconds per year by \cite{israel2004takingpulseshortestorbital}, 
while the gravitational wave decay rate measured by the seismic arrays is approximately -59.8 ms/year between 1987 and 2017 with an uncertainty of 0.0002 ms considering the uncertainty introduced by the increment of the sample frequencies over 30 years.
This decay rate between 1987 and 2017 seems unreasonable if we assume that orbital decays 
caused only the gravitational wave energy loss.
The decay rates in the detections between the years 1984 and 1987 are much smaller
and are not even detectable between the years 1985 and 1987, as seen in Figure~\ref{J0806_column_v10}.
Since 1894 data shows a slight shift in the orbital period, the average orbital decay for a single year for the years 1984 to 1987 averages about -1.79 ms/year 
with an uncertainty of 0.006 ms.
The jump in the orbital period does not appear to be related to the seismic data, as
the other sources do not show similar jumps in the 2017 data.
Ideally, obtaining detections of the J0806 source in years between 1987 and 2017 would shed some light on the timing and cause of this anomaly.

The orbital period derived from the seismic data for M31 UXB-1 was measured to be 7.6969 minutes with an uncertainty of about 3.36  X $10^{-4}$ ms/year.
The orbital decay of M31 UCXB-1 appears to be about -3.364 ms/year with an uncertainty of 0.11 ms/year.
Currently, there are no other orbital decay estimates for M31 UCXB-1.

\begin{table}[!ht]
\setlength{\tabcolsep}{5pt}
\begin{center}
\begin{tabular}{||c c||} 
\hline
J0806  &  2017 \\ [0.9ex] 
\hline
\hline
Period  & 10.67840 min  \\
Uncertainty & 6.54 X $10^{-3}$ ms/yr\\
Orbital Decay & -59.8 ms/yr \\
\hline
\end{tabular}
\caption{Orbital parameters in 2017 for J0806, an ultra-compact white dwarf binary.}
\label{table:1}
\end{center}
\end{table}

\begin{table}[!ht]
\setlength{\tabcolsep}{5pt}
\begin{center}
\begin{tabular}{||c c||} 
\hline
\hline
M31 UCXB-1  & 2017 \\ [0.5ex] 
\hline
Period & 7.69689 min  \\
Uncertainty & 3.360 X $10^{-3}$  ms/yr\\
Orbital Decay & -3.364 ms/yr\\
 \hline
\end{tabular}
\caption{Orbital parameters in 2017 for M31 UCXB-1, a white dwarf-black hole binary.}
\label{table:2}
\end{center}
\end{table}

\begin{table}[!ht]
\setlength{\tabcolsep}{5pt}
\begin{center}
\begin{tabular}{||c c||} 
\hline
\hline
J1539  & 2017 \\ [0.5ex] 
\hline
\hline
Period & 6.90851 minutes \\
Uncertainty & 2.70 X $10^{-3}$  ms/yr\\
Orbital Decay & -2.44 ms/yr\\
 \hline
\end{tabular}
\caption{Orbital parameters in 2017 for J1539, an ultra-compact white dwarf binary.}
\label{table:3}
\end{center}
\end{table}

\begin{table}[!ht]
\setlength{\tabcolsep}{5pt}
\begin{center}
\begin{tabular}{||c c||} 
\hline
\hline
J2243  & 2017 \\ [0.5ex] 
\hline\hline
Period & 8.79521 minutes \\
Uncertainty & 4.38 X $10^{-3}$  ms/yr\\
Orbital Decay & -9.438 ms/yr\\
 \hline
\end{tabular}
\caption{Orbital parameters in 2017 for J2243, an ultra-compact white dwarf binary.}
\label{table:4}
\end{center}
\end{table}

For the J1539 binary system (\cite{Burdge_2019}), the orbital period previously found was about 6.91 minutes.  
The orbital period measured from the 2017 seismic data was 6.9085 minutes.
The orbital decay rate was previously estimated to be (2.373$\pm$0.005) x $10^{-11}$ s/s) or about 
-0.7488 ms/year.
The orbital decay rate estimated from Figure~\ref{J1539_center_v09} is -2.44 ms/year, with an uncertainty of 0.11 ms/year.
The uncertainty is taken from the assumption that that signal is somewhere inside the 32 nano-Hz increment of the Fourier transform.

For J2243, the previous estimated orbital period was about 8.79 minutes (\cite{Burdge_2020}).
The orbital period measured here is about 8.7952 minutes as measured from the 2017 data.
The previously estimated orbital decay for J2243 was about -1.66 X $10^{-11}$ seconds per second (\cite{Burdge_2020}) or -0.432 ms/year.
The orbital decay measured in the 30 year interval between 1987 and 2017 seen in Figure~\ref{J2243_column}
gives a decay rate of about -9.438 ms/year.

\section{Noise}

Removing noise from the IDA and USGS seismic arrays is a challenge.  
Only five years of data have been cleaned sufficiently to allow gravitational wave responses to be detected.
Several other years were attempted, but no obvious gravitational wave signals were detected.  

Professor Greg Beroza of Stanford University and his team spent several months manually removing noise from the IDA data.  
Dr. Beroza provided me with cleaned data recorded between 1984 and 1987.
Later efforts with the 2017 data took several months to clean up, and attempts with data from a few other years failed to produce the signals seen in the years analyzed here.  Seismic stations near the ocean had significantly more noise than those farther inland.  In the results shown here, I generally deleted any station near the ocean. 

A related source of noise might be classified as source-generated noise.
The DC component in Figure~\ref{S2} suggests that even with a simple signal carried by a simple carrier, significant artifacts will be 
generated.  
It is possible that this noise could be reduced by having more samples, for example, or by having a smaller time sample
interval, or by using longer input records.
The sample intervals for the IDA and USGS arrays are set, 
but it is possible that signals from LIGO or LISA would be fine enough to reduce this source noise.  
The use of longer input records would be limited by the changes in the signal frequencies caused by the orbital decay rates.

The results shown here would be even more interesting if we could track sources over the 40 years of IDA and USGS data from the EarthScope archives (EarthScope, 2026).  
To practically denoise 40 years of data would require some automated method of removing the noise.  
Since 40 years of seismic data are available, 
this may produce some insights into the evolution of ultra-compact binary systems over these years.

\section{Signal scanning processing flow}

The  examples in this paper were from known sources.  
This made detections easier, as less data needed to be examined.
More of these detections should be expected as new sources are found,
plus more sources might be discovered by examining the seismic data.

Scanning for gravitational wave signals is the most computationally intensive aspect of this process.
This step generates responses from 31 latitudes and 61 longitudes, 
each response generating 9 polarities.  
Gravitational waves could be compared to shear waves, since motion is generated perpendicular to the direction of propagation in both types of waves. 
For perfectly clean data, only two polarity directions would be needed, but noise and irregularities in the receiver spacings make scanning a range of polarities more likely to be effective.

The intermediate results of the scanning step are a set of 9 polarity traces generated by the sum of all the weighted accelerometer signals from all the detector stations.  
This set of 9 summed traces is generated for each of the 31 by 61 source locations.  
These data are then Fourier transformed, and a range of frequencies are saved to disk.

The weighting of each sample of the input signals involves considerable computation.
This weighting is used to enhance the signal in the desired source direction.
Since the weights are expected to be smooth, the weights are calculated every 10 samples for the recordings from 1984 to 1987 and every 20 samples for the 2017 recordings.
These weights are then interpolated and applied to the data from all of the accelerometer stations. 
This interpolation saves considerable computational cost.

The next step is the blocking step.
The output of the scanning steps is large, about 2.5 Terabytes. 
To make the plotting of the results more convenient,
a shorter version containing a smaller range of frequencies that are ordered by frequency for convenience  is generated from the scanning results.
This smaller dataset is then saved to disk.

The plotting steps read the results of the blocking steps.
This typically uses the blocked data from all five available years.
Inside the plotting step, 
the energy of the various polarities from the scanning step are compared,
and the strongest polarity data are displayed in the plots.
The data are displayed in a Mollweide coordinate system.
These results are then plotted to produce the figures in this paper.

\section{Discussion}

The results shown here are preliminary, and the methods for scanning for gravitational wave signals can be improved. The binary star sources detected here were previously discovered.  It would be desirable to be able to detect new unknown sources and perhaps map their locations.  The locations of these sources are not well resolved due to the nature of the gravitational waves and the irregularity of the detector locations, as well as the variation of the signals with ecliptic latitude.  

The images of the sources are sensitive to the frequency increment, which is set by the length of the data and the zero-padding used for the Fourier transform.  
In Figure~\ref{J2243_column}, the 2017 data for J2243 needed a slightly different frequency increment than the other years to optimally extract the signal.
When a signal has a frequency that falls across two frequency samples generated by the Fourier transform, padding the input data slightly shifts the source frequency to get a stronger response.  
The algorithm used here would need to be modified for sources with rapidly decaying orbits. 
This fast decay would spread the signal out over a range of frequencies within a year, weakening the signal.

As mentioned earlier, sources with locations near the ecliptic poles
will detect an almost constant frequency unchanged throughout the Earth’s orbit in a year, 
while sources closer to the ecliptic plane will produce considerable variation in their frequencies due to the Doppler effect. 
Also, there will be delays in the signal when the Earth is on the opposite side of its orbit with respect to the source due to the Roemer correction, 
if the delays create phase shifts that weaken or cancel out the signal.
 
There are several methods to make the Roemer corrections and to adjust the signal for the Doppler effect.  
It might also be possible to interpolate the data to correct for the Roemer correction, but interpolation is likely to destroy the signal since we typically require carrying the last few bits in the data accurately to extract the signal.
A better approach to these issues would be to change the Fourier transforms.
The required frequency shifts and the Doppler effect could be addressed by using a slow Fourier transform that has the output frequency samples following the expected shifts.
This is likely to be computationally expensive, but if only a small frequency range is transformed, it might be practical.

There are several problems with extracting the signal amplitudes.
One is that the accelerometers are not calibrated for the very low frequencies considered here.
Another is that the response of the Earth to a gravitational wave signal is presently unknown, 
although it could be modeled.  
Depending on the complexity of the model, this could take a significant amount of computation and effort.
Aside from the large scale response of the Earth to a gravitational wave signal, there  are the local variations in the near-surface and the coupling of the detectors to the Earth.
These effects might be considered as examples of source noise, that is, noise generated by the source energy interacting with the 
environment near the detectors. 
Although a better understanding of the detector environment might help reduce the source noise,
it is not always possible to get suitable information about the detector environment.

Another challenge in obtaining accurate signal amplitudes is that the carrier signal is not completely known.
I assume that the cleanest carriers are the tides created by the Sun and Moon.
Random noise from the environment as a carrier signal may also contribute to the results generated by the stochastic resonance, but this might be difficult to quantify.

There may be other methods of obtaining signals using similar approaches to detecting gravitational waves. Although the detectors in the seismic network discussed here are very sensitive and cover many years, there may be other types of detectors that would be even more sensitive and better suited for these detections.  The use of digital acoustic sensors (DAS) optical cables to measure seismic motions might be possible if long-term continuous recording is available.
This might make each detector station appear to have many detectors, perhaps reducing the background noise. 

Longer LIGO detector recordings,
such as those used by \cite{Abbott_2010}, could be more sensitive than those from IDA and USGS arrays.
The LIGO recordings have the advantage that they are likely to have less noise and are more sensitive
than seismic detectors.
The LIGO recordings may also directly measure gravitational waves without the complexity of the Earth's response to the measured signals.
However, the global array of accelerometers might be considered to be using the Earth as an antenna, which would be larger than the 
arms of the LIGO detector, making it more sensitive to weak events.
It would be interesting to make a comparison between these two types of measurements.  

More sensitive space-based gravitational wave detectors might also be able to use continuously sampled measurements to detect even weaker signals.
In particular, LISA, the Laser Interferometer Space Antenna, might use the methods here to extend its sensitivity to detect gravitational wave signals 
that are weaker than those it could directly detect.

\section{Conclusion}

This work is a natural extension of previous gravitational wave exploration.
Both this work and previous efforts address the detection of extremely small signals.

The critical issue in detecting weak signals, in this case gravitational waves, 
is that we need to detect signals that are much weaker than would conventionally be considered possible.
The key to this ability is to measure the perturbations of a weak signal on a stronger carrier.
Without the stronger carrier signal, the weak signal would not excite the detector.  
This stronger carrier signal may be tidal distortions on the Earth or it may be random noise,
as was used for sign-bit seismic exploration. 

Geophysical techniques such as Vibroseis, sign-bit recording, beam steering, acquisition footprint, and long recorded signals contributed to this work. The detection of seismic signals from very weak seismic sources might also be useful in the continuous geophysical monitoring of geological reservoirs, including those for 
$\mathrm{CO_2}$ and hydrogen storage (Faure and Spitz, 2006). Permanent sources, such as piezoelectric ones, would be inexpensive compared to conventional seismic sources. Since these sources produce long signals, extracting reflections from weak permanent sources and permanent receivers might be practical.  

The results presented here are preliminary efforts, and although extending these methods will require
significant work, there is the possibility of producing significant improvements to these results. 
These methods might also be applied to continuous LIGO measurements, as done by \cite{Abbott_2010}, which are likely to 
have much less noise, although sensor sampling is coarser.
It is possible that these methods could help increase the sensitivity of the Laser Interferometer Space Antenna (LISA) when it is launched in about 2035, although LISA is likely to directly detect the sources shown here in the future.

The results presented here are reproducible. Contact the corresponding author to obtain the input data and the programs needed to recreate the figures.

I have demonstrated that four binary sources of gravitational waves have been detected using world-wide networks of seismic detectors. 
Very accurate orbital period measurements that match the telescopic observations have been obtained. These ideas have applications not only to gravitational wave measurements but also to long-term geophysical reservoir monitoring using weak sources. 
More efforts are needed to extend these methods to extract even weaker signals.  
Opportunities also exist to detect other types of gravitational wave sources, and there are also opportunities to use other detectors.

\section{Acknowledgments}

I would like to express my appreciation to Professor Sergey Fomel of the University of Texas at Austin and Professor Jon Claerbout of Stanford University for their support of this somewhat unconventional research project. 
I especially thank Professor Greg Beroza of Stanford University for providing the cleaned original IDA data.  These data were the basis for much of this work. 
Professor Aaron Zimmerman of the University of Texas at Austin and I had several conversations about the ideas behind this work.
I thank the sponsors of the Texas Consortium for Computational Seismology and the Stanford Exploration Project for supporting this work.
 I also thank the International Deployment of Accelerometers and the United States Geological Survey who built and maintain the seismic arrays used here.
I suspect that they did not foresee this application of their work.
EarthScope has archived these seismic data and made them easily available (\cite{EarthScope}). The Texas Advanced Computing Center provided some of the computer power for this work.
The LIGO organization also deserves my thanks for inspiring this project.

% - use BibTeX with the regular commands:
   \bibliographystyle{seg} % style aa.bst
   \bibliography{tspaper.bib} % your references Yourfile.bib

\end{document}